\RequirePackage[2020-02-02]{latexrelease}

\documentclass[aps,prb,amsmath,amssymb,reprint]{revtex4-2}

\usepackage{graphicx}   
\usepackage{dcolumn}    
\usepackage{bm}         

\usepackage[usenames,dvipsnames]{xcolor}
\usepackage{epigraph}
\usepackage[normalem]{ulem}
\usepackage{soul}

\usepackage{rotating}
\usepackage{blindtext}
\usepackage{setspace}
\usepackage{amsmath}
\usepackage{amssymb}

\usepackage{upgreek}    
\usepackage{textcomp}   

\usepackage{fancyvrb}   
\usepackage{verbatim}
\usepackage{alltt}

\usepackage{xfrac}      
\usepackage{framed}
\usepackage[loadonly]{enumitem}

\usepackage{appendix}
\usepackage{fancyhdr}

\usepackage[hyperfootnotes=false]{hyperref}
\hypersetup{
  colorlinks=true,
  urlcolor=blue,    
  citecolor=black,  
  linkcolor=black
}

\makeatletter
\AtBeginDocument{%
  \hypersetup{pdfborder={0 0 1},citebordercolor={0 1 1},urlbordercolor={1 1 1}}%
  \DeclareRobustCommand*\ref{\@refstar}
  \let\origbibsetnum\NATx@bibsetnum
  \def\NATx@bibsetnum#1{\origbibsetnum{99}}%
}
\makeatother

\begin{document}

\title{Disorder-driven emergence of spin glass states in ZnFe$_{2}$O$_{4}$ particles \\}

\author{M. Viswanathan,$^{1}$* D. Venkateswarlu,$^{1}$ F. Stromberg,$^{2}$ J. Landers,$^{2}$ W. Keune,$^{2}$ H. Wende,$^{2}$ and P. S. Anil Kumar$^{1}$*}
\affiliation{$^{1}$Department of Physics, Indian Institute of Science, Bangalore-560012, India.}

\affiliation{$^{2}$Faculty of Physics and Center for Nanointegration Duisburg-Essen (CENIDE), University of Duisburg-Essen, D-47057 Duisburg, Germany.}

\vspace{-2mm}

\date{\today}

\begin{abstract}

Magnetic ordering in ZnFe$_{2}$O$_{4}$ plays a crucial role in its physical properties, such as intrinsic magnetic moment and transition temperature. Microcrystalline ZnFe$_{2}$O$_{4}$ exhibits antiferromagnetic ordering, while in the nanocrystalline counterpart this order is disturbed, resulting in enhanced magnetic moment and a shift in the transition temperature. The nanocrystalline sample also shows glassy characteristics, which are absent in the microcrystalline form. \textit{H}/\textit{T} scaling analysis of the hysteresis and the frequency dependence observed in the ac susceptibility measurements confirm spin glass behaviour rather than a superparamagnetic origin. In-field and zero-field M{\"o}ssbauer spectroscopy studies corroborate the presence of spin canting and allow estimation of the cation distribution, which is linked to the emergence of spin-glass-like behaviour. While residual superparamagnetism cannot be completely excluded from the zero-field M{\"o}ssbauer spectra, the overall magnetic dynamics are dominated by spin glass characteristics.

\end{abstract}
\vspace{-4mm}

                         
\maketitle
%
\section{INTRODUCTION}
\vspace{-5mm}
Magnetic ordering temperatures in fine nanoparticles are lower than in bulk material when particle size approaches the magnetic correlation length \cite{aa}. Depending on the magnetic structure, additional size-dependent effects may also contribute, adding further complexity. The origin of the size dependence of Curie temperature ($\textit{T}_{\text{c}}$) in e.g. MnFe$_{2}$O$_{4}$ nanopowders stirred a controversy. Initially linked to finite size effects \cite{a1,b1}, later it was explained based on random cationic distribution \cite{r1,r2}, which increases exchange energy ([Fe$^{3+}_{(\text{A})}$ - Fe$^{3+}_{(\text{A})}$] $>$ [Mn$^{2+}_{(\text{A})}$ - Fe$^{3+}_{(\text{A})}$]), shifting $\textit{T}_{\text{c}}$ \cite{r3,r4}. Another aspect to be considered is that cation distribution, established during particle formation, could itself depend on particle size \cite{brabers}. The variation of inversion parameters with particle size highlight the importance of ion occupation for magnetic properties in spinel nanoparticles \cite{bb}. ZnFe$_{2}$O$_{4}$ is a normal spinel where divalent cations occupy tetrahedral (A‑site), and trivalent cations occupy octahedral (B‑site) positions, leading to an antiferromagnetic spin configuration. Although Fe$^{3+}$ is expected to reside only at the B site in ideally ordered ZnFe$_{2}$O$_{4}$, a partially ordered state with some B-site Zn$^{2+}$ is common \cite{r5}. Bulk ZnFe$_{2}$O$_{4}$ exhibits short-range antiferromagnetic correlations well above its Néel temperature ($\textit{T}_{\text{N}}$), which coexist with long-range order below $\textit{T}_{\text{N}}$. This short-range ordering was attributed to its intrinsic nature rather than a partial inversion ($<$1\%), highlighting complex magnetic ordering in bulk ZnFe$_{2}$O$_{4}$ \cite{Schiessl1996}. Subsequent studies proposed a weak ferromagnetic component \cite{Jesus2014} and ferrimagnetic clusters \cite{Hernando2022} accounting for the anomalous Curie-Weiss behaviour. While a ferromagnetic contribution was required to adequately describe the paramagnetic data \cite{Jesus2014}, exclusive treatment using the Curie-Weiss law yielded exceptionally large effective moments of 80\textbf{--}710 $\mu_{\text{B}}$ \cite{Hernando2022}. Nevertheless, meaningful Curie constants for bulk ZnFe$_{2}$O$_{4}$ samples were obtained from high-temperature data (300 to 800 K) \cite{r5}. With a decrease in particle size, neutron diffraction showed that ion occupation becomes more random, making it challenging to resolve the effects of particle size and site occupation on the magnetic ordering temperature \cite{r6}.

Unlike most \textit{X}Fe$_{2}$O$_{4}$, in low-dimensional ZnFe$_{2}$O$_{4}$, increasing random ion placement enhances A- to B-sublattice exchange coupling, perturbing antiferromagnetic ordering, resulting in a net magnetisation and an increase in the magnetic ordering temperature. This could depend on the octahedral-site preference energies for the cations \cite{Urusov1983}, and the alteration in $\textit{T}_{\text{N}}$ has been associated with the reversal of the placement of Zn$^{2+}$ and Fe$^{3+}$ between the A and B sites, especially at regions near the particles’ surface \cite{Li2004}. Nevertheless, observations and interpretations of nanocrystalline ZnFe$_{2}$O$_{4}$ remain controversial, regarding its fundamental magnetic characteristics. Despite no definitive conclusions on the magnetic ordering, it was noted that spins at the B site are either parallel or antiparallel to the applied magnetic field and locally canted, and the magnetic properties of ZnFe$_{2}$O$_{4}$ nanoparticles are masked by fast relaxation processes like superparamagnetism \cite{r16}. Similarly, Cu substitution in zinc ferrite shows magnetic variations: Cu$_{1-x}$Zn$_{x}$Fe$_{2}$O$_{4}$ with \textit{x} $\leq$ 0.8 exhibits a ferrimagnetic phase progressively switching to glassy behaviour (\textit{x} $\geq$ 0.9) \cite{xx}. Interestingly, the same authors showed that \textit{x} $\geq$ 0.6 exhibited ferromagnetic order coexisting with a glassy magnetic system, wherein \textit{T}$_{\text{c}}$ is inversely proportional to the Cu content \cite{yy}. In another study on Cu$_{0.3}$Zn$_{0.7}$Fe$_{2}$O$_{4}$, different behaviour was observed, with spin glass and cluster glass transitions around ca. 49 and 317 K, respectively \cite{zz}. In the bigger picture, adding Cu$^{2+}$, a \textit{d}$^{9}$ (S=$\frac{1}{2}$) system susceptible to Jahn-Teller distortion, leads to distorted octahedra; however, its electronic role in magnetic ground states of Cu$_{1-x}$Zn$_{x}$Fe$_{2}$O$_{4}$ remains unclear. Remarkably, even at ultra-low concentrations, Cu$^{2+}$ in ferrites (90Fe:8Cr:2Cu) retains distorted octahedral coordination \cite{Lais2021}. In ferrimagnetic materials, it has been proposed that the canted spins are located at the surface and frozen into a ``spin glass-like'' phase due to broken exchange bonds at the surface. This results in spin disorder, with multiple configurations similar in total energy, allowing spins to adopt any orientation \cite{r11,r12}. Yet, with no firm conclusions established, spin canting has been attributed to either a spin-glass-like surface layer or grain boundary anisotropy \cite{r17}. These assumptions have shaped the prevailing interpretation of the material's magnetic ground state, reinforcing the perception of nanocrystalline ZnFe$_{2}$O$_{4}$ as exhibiting superparamagnetic characteristics \cite{spm_new1,spm_new2,spm_new3,spm_new4,spm_new5}.

Ferrite nanoparticles are used in medical diagnosis and treatment, where their superparamagnetic relaxation is utilised in magnetic resonance imaging \cite{medical_mri1,medical_mri2} and magnetic hyperthermia cancer therapy \cite{medical_hyperthermia1,medical_hyperthermia2}. ZnFe$_{2}$O$_{4}$, with its inversion and associated order-disorder effects, can enhance magnetisation, making it promising in biomedical technologies. In ferrites, while disordered magnetic phases such as spin glasses are predicted based on bond percolation \cite{r18}, the understanding of magnetic ordering and spin canting leading to glassy behaviour remains incomplete, necessitating comprehensive investigations on the magnetic characteristics of ZnFe$_{2}$O$_{4}$. This article examines correlations between magnetic structure, spin frustration, spin glass behaviour, and cation occupation, using ac susceptometry, dc magnetometry (time-, field- and temperature-dependent), and M{\"o}ssbauer spectroscopy. For this purpose, we studied ZnFe$_{2}$O$_{4}$ nanoparticles calcined at different temperatures from 200 to 1300 $^{\text{o}}$C, impacting particle size as well as cationic distribution, thereby also tuning the particles’ magnetic structure.

\vspace{-6.5mm}

\section{EXPERIMENTAL}
\vspace{-3mm}
ZnFe$_{2}$O$_{4}$ samples were prepared by the coprecipitation method using metal nitrates and NaOH. The ``as prepared'' samples were then calcined at 200, 500, and 1300 $^{\text{o}}$C and are labelled ZF200, ZF500, and ZF1300 in further discussions, respectively. For ZF200, the as prepared powder was calcined at 200 $^{\text{o}}$C for 12 h, followed by pelletising and calcination at 200 $^{\text{o}}$C for 2 h and furnace cooling. ZF500 was calcined at 500 $^{\text{o}}$C for 6 h, followed by pelletising and recalcining at 500 $^{\text{o}}$C for 2 h. ZF1300 was calcined at 1300 $^{\text{o}}$C prior to which it underwent two intermediate calcination steps: 500 $^{\text{o}}$C for 5 h and 800 $^{\text{o}}$C for 6 h.

X-ray powder diffraction at room temperature was collected using the Philips X'Pert Pro diffractometer with CuK$\alpha$ radiation. The X-ray diffraction profile and corresponding crystallite sizes of the low-temperature annealed samples obtained from Scherrer's equation are shown in Figure S1 and Table S1, respectively, of the Supplemental Material (SM) \cite{SM}. The corresponding Le Bail fits are shown in Figure S2. dc magnetic measurements were performed using a SQUID magnetometer (Quantum Design) at constant temperatures between 2 and 300 K with varying magnetic fields of up to 5 T, and field-cooled (FC) and zero-field-cooled (ZFC) measurements at a constant magnetic field of 100 Oe. ac susceptibility measurements were conducted with a magnetic field of 178 mOe at frequencies between 15 Hz and 1 kHz, performed with a commercial system (CryoBIND).

M{\"o}ssbauer spectra at 4.3 and 80 K were recorded using liquid helium bath cryostats, utilising a cryostat with a split-pair solenoid for spectra in applied magnetic fields of 5 T. We used a $^{57}$Co(Rh) source moved in constant acceleration mode. In-field M{\"o}ssbauer spectra were reproduced via two hyperfine field distributions representing A- and B-site Fe$^{3+}$ contributions, and deformations of the sextet absorption lines at 4.3 K without an external magnetic field were considered by utilising a many-state relaxation model \cite{Jones1986}.

\vspace{-6mm}
\section{RESULTS AND DISCUSSION}
\vspace{-3mm}

\begin{figure}[h!]
\centering
\includegraphics[scale=0.323]{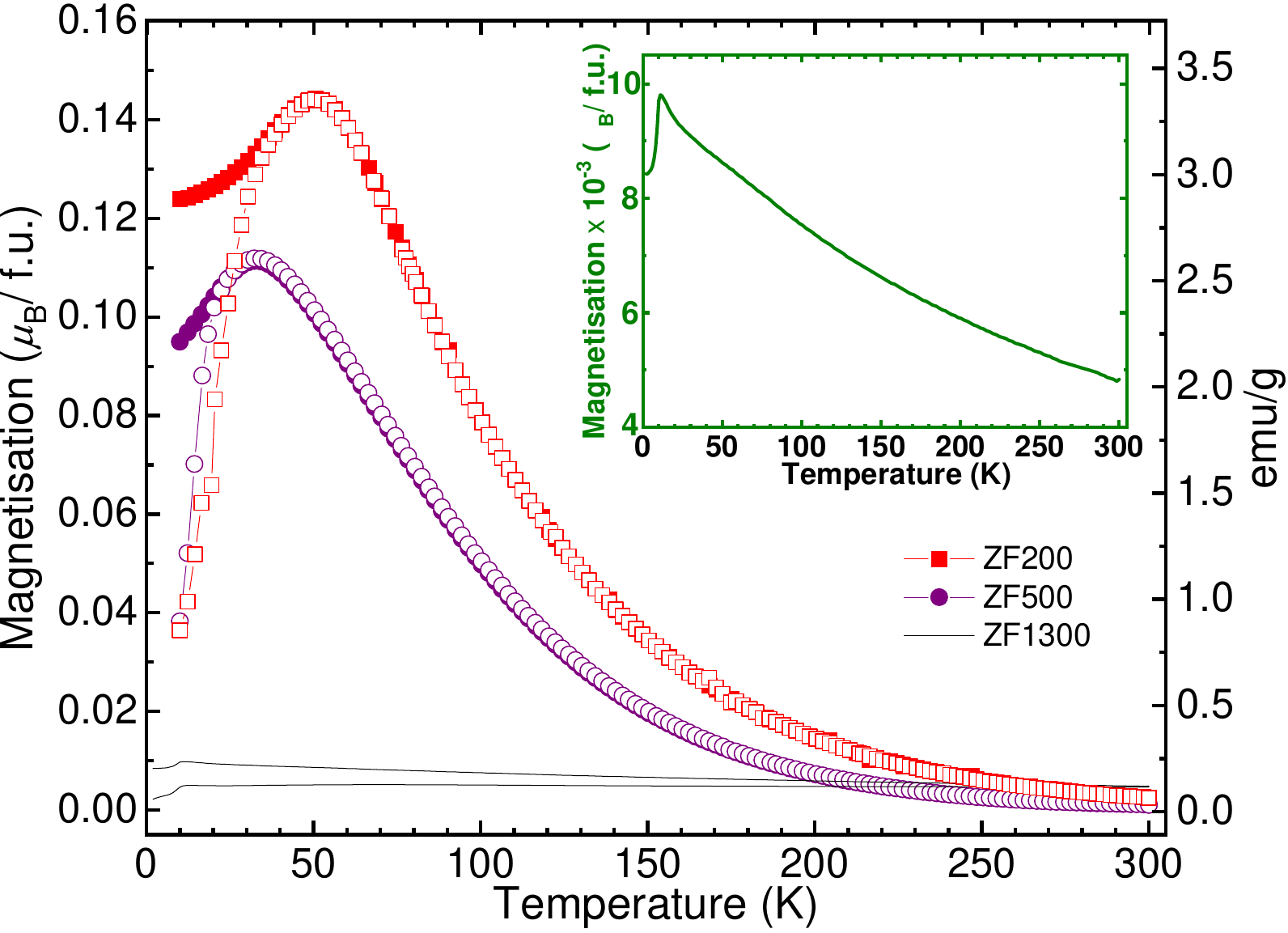}
\vspace{-5mm}
\caption{FC and ZFC Magnetisation of ZnFe$_{2}$O$_{4}$ samples at \textit{H}$_{\text{\text{dc}}}$ = 100 Oe. Inset shows the details of ZF1300, whose $\textit{T}_{\text{N}}$ $\approx$ 11 K (FC).}
\vspace{-3.0mm}
\label{fig:FC_ZFC}
\end{figure}

FC and ZFC magnetisation data recorded at $H_{\text{dc}}$ = 100 Oe for all samples are shown in Figure~\ref{fig:FC_ZFC}. FC-magnetisation for all three samples, deviating from the typical Brillouin-like behaviour of ferromagnets, suggests antiferromagnetic (AFM) ordering, though it could also indicate spin glass (SG) or superparamagnetic (SPM) characteristics. It is to be noted that the transition temperature and magnetisation are the lowest for ZF1300, while being the highest for ZF200, and that the samples annealed at 200 and 500 $^{\text{o}}$C indicate spin glass characteristics, as verified by ac susceptometry experiments in the following discussions. This decreasing trend of freezing temperature and magnetisation upon higher calcination temperature has been previously assigned to the cationic disorder and its effects on exchange interactions \cite{r1,r2,r3,r4}. The inset of Figure~\ref{fig:FC_ZFC} clearly shows $\textit{T}_{\text{N}}$ $\approx$ 11 K for ZF1300. The magnetisation is much lower compared to that of the other samples, also verifying a predominant antiferromagnetic state with a minuscule net magnetic moment for a calcination temperature of 1300 $^{\text{o}}$C, while ZF500 and ZF200 display pronounced and broadened peak features at higher temperatures in the range of 30-50 K.

%

%
\begin{figure*}[ht!]
\centering
\includegraphics[scale=0.66]{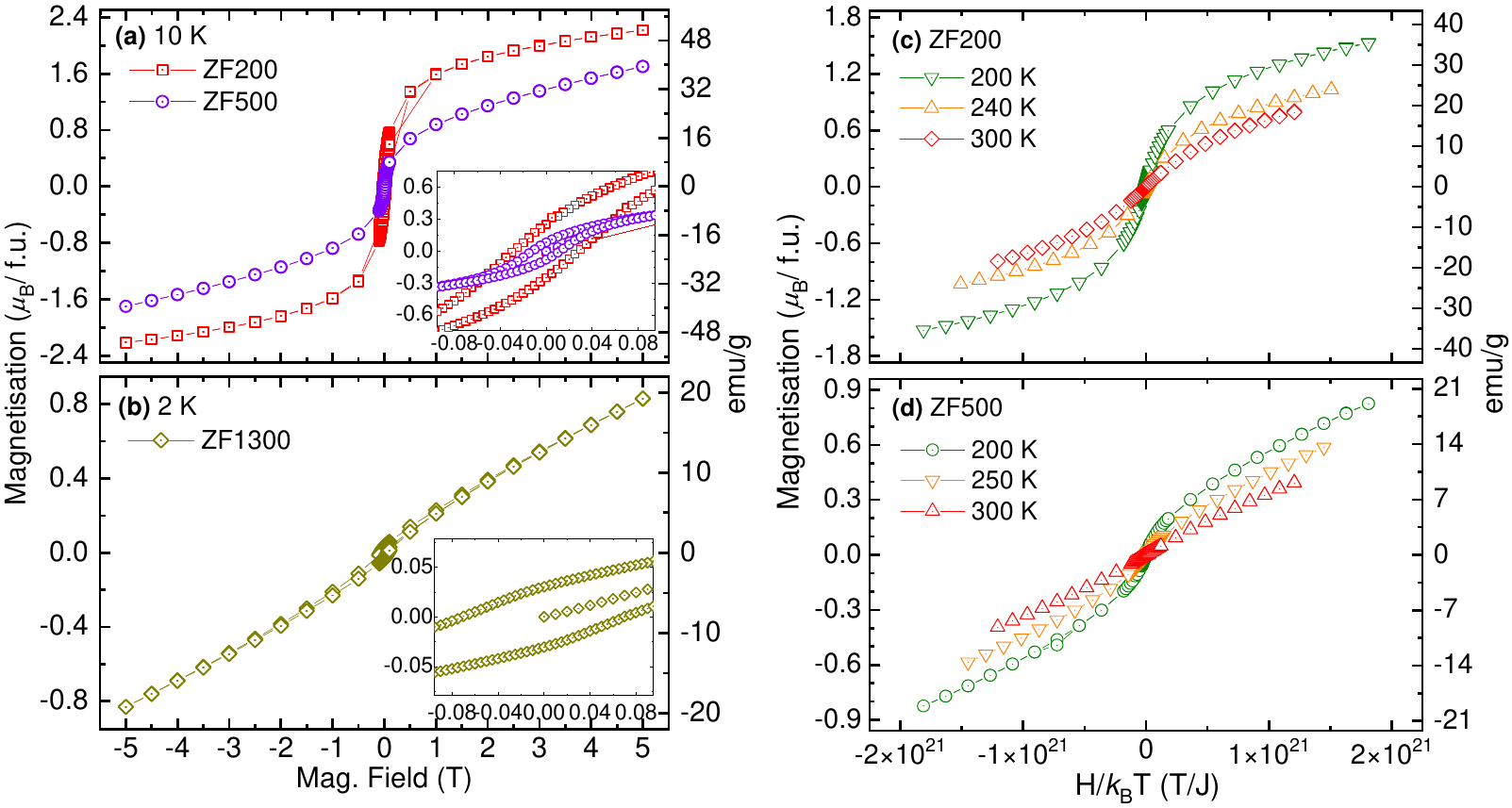}
\vspace{-6.5mm}
\caption{(a) Magnetic hysteresis of ZnFe$_{2}$O$_{4}$ at (a) 10 K and (b) 2 K. Insets show the presence of remanance and coercivity. \textit{H}/\textit{T} scaling of (c) ZF200 and (d) ZF500 at various temperatures in the paramagnetic regime.}
\vspace{-5.5mm}
\label{fig:Hysteresis}
\end{figure*}

Figure~\ref{fig:Hysteresis}(a) illustrates the magnetic hysteresis at 10 K for ZF200 and ZF500. At a magnetic field of 5 T, the magnetisation per formula unit is 2.2 $\mu_{\text{B}}$ ($\approx$51.4 emu/g) for ZF200, and decreases to 1.7 $\mu_{\text{B}}$ ($\approx$39.4 emu/g) for ZF500. The higher magnetisation values suggest a partially inverted state, indicating a high saturation magnetisation, if attainable. Correspondingly, the coercivity also decreases, with values of 287 and 122 Oe for ZF200 and ZF500, respectively. The observed increase in magnetisation for smaller particles (average diameters discussed below) is attributed to higher cationic disorder, which diminishes upon calcination at higher temperatures, indicating a progressive trend towards long-range AFM ordering. The higher values of magnetisation evidence the departure of the magnetic ground state away from conventional AFM due to strong spin frustration, along with the presence of a bulk like AFM ordering as seen from the FC/ZFC magnetisation curves. Further insights into the AFM ordering are obtained from magnetic hysteresis at 2 K, sufficiently far below \textit{T}$_{\text{N}}$, as depicted in Figure~\ref{fig:Hysteresis}(b). At a maximum field of 5 T, ZF1300 exhibits a lesser magnetisation of 0.85 $\mu_{\text{B}}$/F.U. ($\approx$19.2 emu/g), compared to the magnetisation of ZF200 and ZF500 samples at 10 K, that is, less than half the magnetisation despite five times less thermal energy. This demonstrates that ZnFe$_{2}$O$_{4}$ calcined at 1300 $^{\text{o}}$C exhibits better AFM ordering with the lowest net magnetisation, while recognising that partial Zn$^{2+}$/Fe$^{3+}$ site swapping is common \cite{r5}. The presence of coercivity in ZF1300 at 2 K could be due to the residual presence of uncompensated spins in the long-range AFM ordering. Between measurements at different temperatures, the samples were warmed up to 300 K to avoid possible memory effects.

Figure~\ref{fig:FC_ZFC} illustrated the distinct decreasing trend in transition temperatures for samples annealed at higher temperatures. Based on X-ray diffraction data of ZnFe$_{2}$O$_{4}$ samples (see Figure S1 of SM \cite{SM}), we find average particle diameters of $\approx$4.2 nm and $\approx$17.1 nm for ZF200 and ZF500, respectively. In combination, these two observations contradict the expectation for superparamagnets to exhibit blocking temperatures proportional to the particle volume \cite{r20}. To therefore evaluate the samples' high-temperature behaviour more thoroughly in this regard, M(H) curves recorded at 200 to 300 K were studied: SPM particles typically follow the Langevin function and exhibit two common features above the blocking temperature ($\textit{T}_{\text{B}}$), the absence of hysteresis and, particularly, they demonstrate \textit{H}/\textit{T} scaling, where \textit{M}(\textit{H}/\textit{T}) at various temperatures above $\textit{T}_{\text{B}}$ almost overlap \cite{r21}. For \textit{M}(\textit{H}/\textit{T}) curves of ZF200 and ZF500 shown in Figures~\ref{fig:Hysteresis}(c) and \ref{fig:Hysteresis}(d), while no open hysteresis is visible, the magnetisation curves at different temperatures do not overlap. This marked deviation, despite the temperatures differing by only a small factor of $\approx$1.2 to 1.5, further contradicts standard superparamagnetic properties present in the ZnFe$_{2}$O$_{4}$ material.

\begin{figure}[h!]
\centering
\includegraphics[scale=0.387]{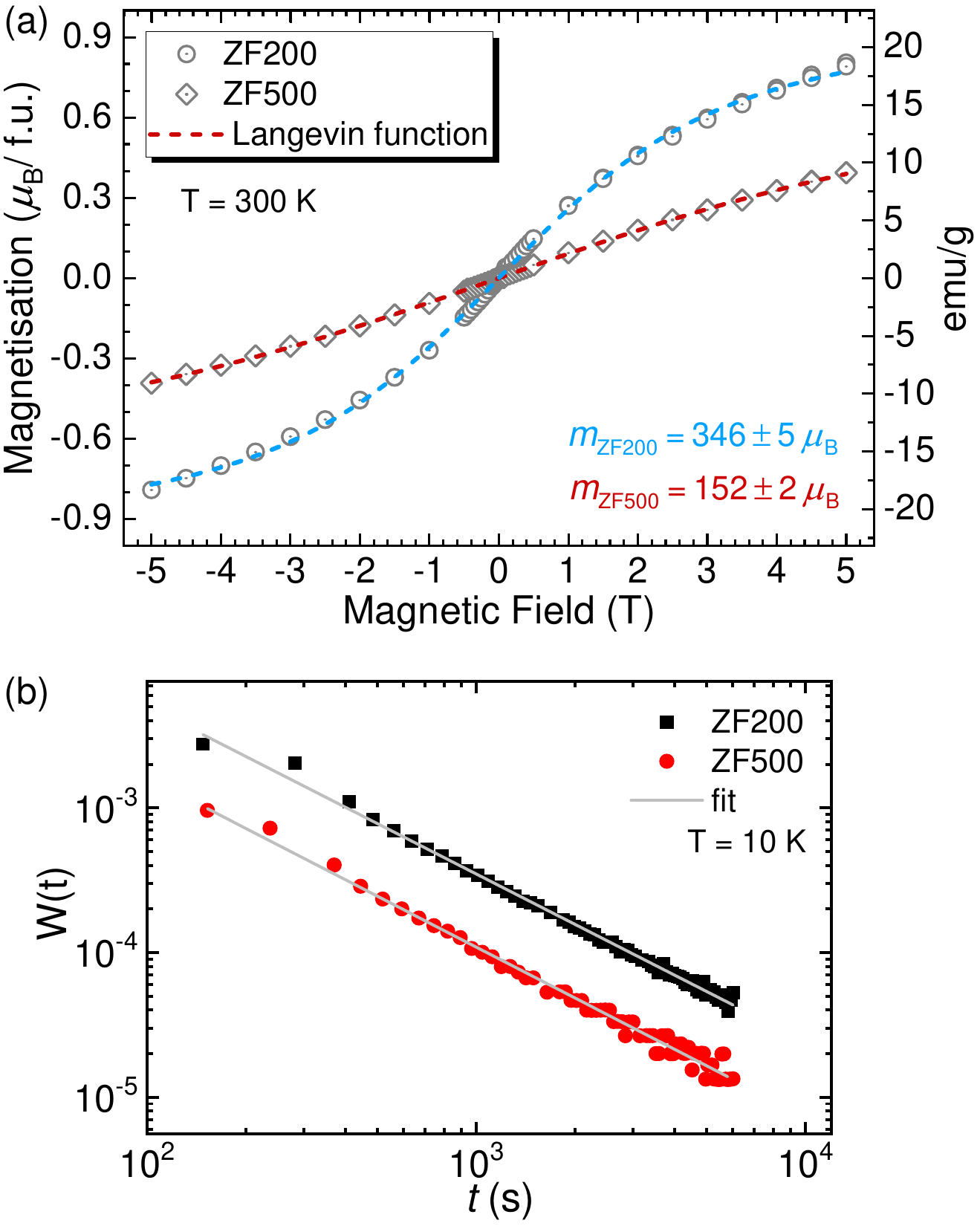}
\vspace{-6.5mm}
\caption{(a) \textit{M}--\textit{H} curve of ZF200/ZF500 at 300 K and the corresponding Langevin fits; these data are the same as those in Figures~\ref{fig:Hysteresis}(c) and~\ref{fig:Hysteresis}(d). (b) Remnant relaxation rate at 10 K. Straight lines represent the best fit.}
\label{fig:Langevin_fit}
\vspace{-5mm}
\end{figure}

An additional valuation to affirm this argument is by the examination of the magnetisation curve regarding its conformity to the Langevin paramagnetic function \textit{M}(\textit{x})=coth(\textit{x})--1/\textit{x}, for a magnetic moment \textit{m} influenced by an applied field, wherein \textit{x} equals \textit{mH}/\textit{k}$_{\text{B}}$\textit{T}. \textit{m} represents the net magnetic moment within a particle; for example, \textit{m} is on the order of 10$^{4}$ $\mu_{\text{B}}$ for Co particles of 5--6 nm in the SPM state \cite{McHenry1994,Held2001}. The correlation of \textit{m} with the particle size, being proportional to the particle magnetic volume, usually evident in the magnetic behaviour of superparamagnetic particles, is not observed in our ZnFe$_{2}$O$_{4}$ samples: From the Langevin fit [see Figure~\ref{fig:Langevin_fit}(a)], ZF200 and ZF500 with an average particle diameter of $\approx$4.2 nm and $\approx$17.1 nm, exhibit \textit{m} = 346\,$\pm$\,5 and 152\,$\pm$\,2 $\mu_{\text{B}}$ respectively. Even considering the marked variation in magnetisation due to different cation distributions, the moments are substantially smaller than those commonly reported for superparamagnetic nanoparticles of comparable size, and the decreasing trend in \textit{m} with increasing particle size is inconsistent with conventional superparamagnetism. Previous studies on ZnFe$_{2}$O$_{4}$ have nevertheless reported \textit{m} values of the same order of magnitude (530–739 $\mu_{\text{B}}$) from Langevin-function fits \cite{Devi2021}, although these were attributed to superparamagnetic behaviour. Given the presence of short-range ordering well above $\textit{T}_{\text{N}}$ in bulk ZnFe$_{2}$O$_{4}$ \cite{Schiessl1996}, together with deviations from the Curie-Weiss law \cite{Jesus2014,Hernando2022}, the enhanced prevalence of such short-range correlations in the disordered ZF200 and ZF500 samples may contribute to the \textit{m} values. Furthermore, the measured \textit{m} values represent the cumulative magnetic moments of the entities within the particles rather than those of isolated atoms. In summary, ZF200 and ZF500 exhibit strong deviations from superparamagnetic characteristics, namely considerably lower \textit{m} values, the inverse trend in transition temperatures with particle volume and the disagreement with standard Langevin \textit{M}(\textit{H}) behaviour. The overall analysis of dc magnetisation presents a substantial deviation from the usual SPM features in ZnFe$_{2}$O$_{4}$ samples calcined at lower temperatures.

As an alternative means to describe magnetic dynamics displayed by our samples, a collective relaxation process exists in strongly interacting systems, which could give rise to characteristic features observed in spin glasses \cite{r8}. A relaxation mechanism based on Monte Carlo simulation was proposed, where the slow relaxation processes of magnetic nanoparticles cause SG behaviour by considering the dipolar interactions \cite{r22}. The relaxation rate, represented by \textit{W}(\textit{t}) = \textbf{--}(\textit{d}/\textit{dt})ln\textit{M}(\textit{t}), declines according to a power law, specifically \textit{W}(\textit{t}) = At$^{-\textit{n}}$, where \textit{n} is the exponent. This exponent is dependent on the density of the particles and, subsequently, on the magnetic interactions. It is noted that if \textit{n} $\geq$ 1, it could designate SG-behaviour. For this approach, the sample was field-cooled in the presence of an external magnetic field (5 T) to the desired temperature (10 K). The field was then increased to 5 T and brought back to 0 T, thus allowing us to measure the change in remnant magnetisation as a function of time. Figure~\ref{fig:Langevin_fit}(b) shows the decline of \textit{W}(\textit{t}) for ZF200 and ZF500 samples, from which \textit{n} was found to be 1.16 and 1.17 for ZF200 and ZF500, respectively, clearly indicating the signature of SG-behaviour.

\begin{figure}[htbp]
\centering
\includegraphics[scale=0.505]{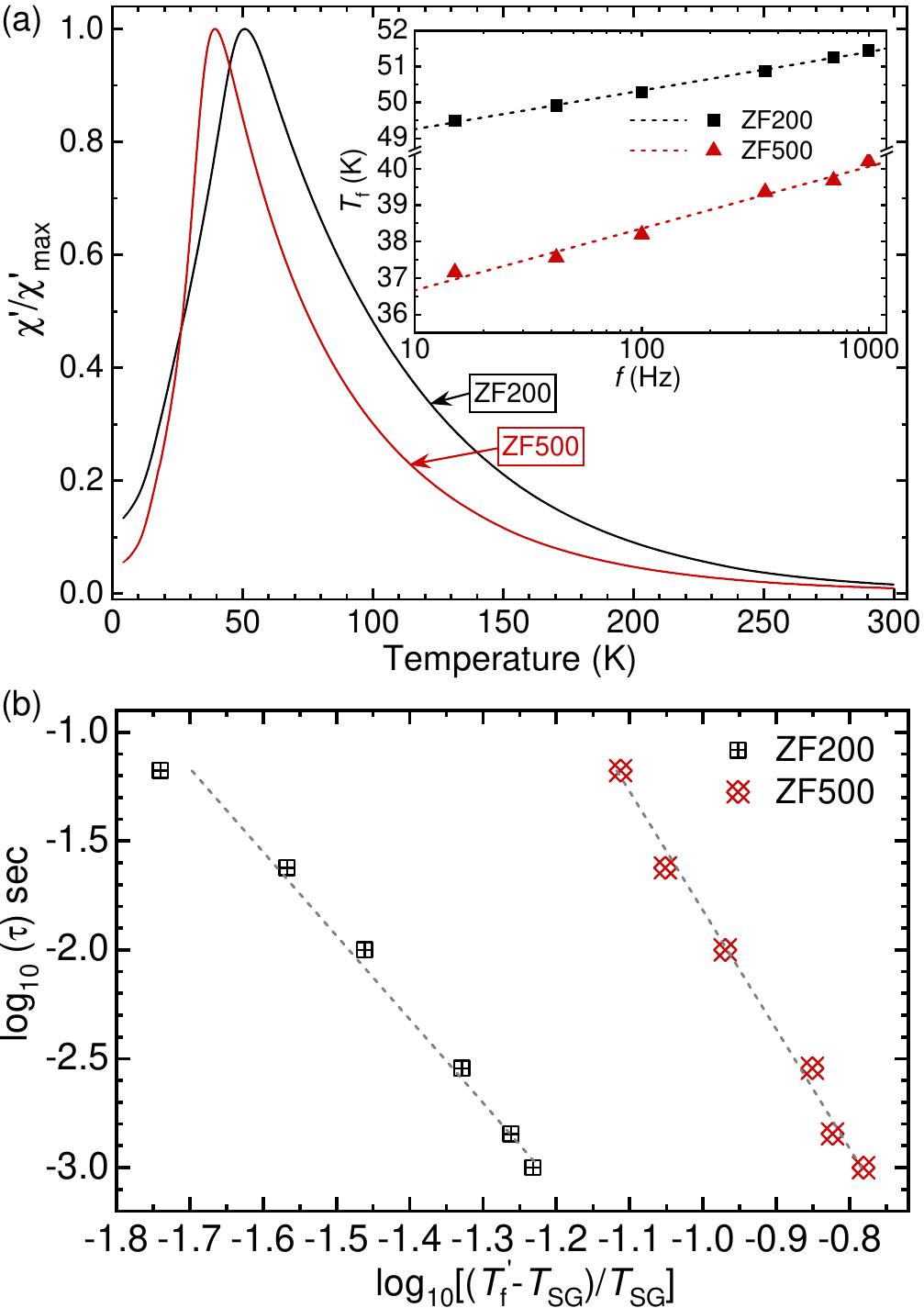}
\vspace{-5.5mm}
\caption{(a) ac susceptibility of ZF200 and ZF500 samples with \textit{H}$_{\text{ac}}$ = 178 mOe at \textit{f} = 350 Hz. The inset shows the frequency dependence of freezing temperature and its fit. (b) Dependence of $\tau$ with log$_{10}$[\textit{T}$_{\text{f}}$' \textbf{--}\textit{T}$_{\text{SG}}$)/\textit{T}$_{\text{SG}}$] for ZF200 and ZF500.}
\label{fig:AC_Susceptibility}
\vspace{-5mm}
\end{figure}

Further analysis was carried out via ac susceptometry with \textit{H}$_{\text{ac}}$ = 178 mOe, which is shown in Figure~\ref{fig:AC_Susceptibility}(a). ZF200 and ZF500 exhibit a frequency dependence, which is characteristic of spin glasses [shown in the inset of Figure~\ref{fig:AC_Susceptibility}(a)]. The difference in freezing temperature as a function of frequency, $\Delta$\textit{T}$_{\text{f}}$ is denoted as $\Delta$\textit{T}$_{\text{f}}$($\omega$)=(\textit{T}$_{\text{f}}^{1 \text{KHz}}$\,\textbf{--}\,\textit{T}$_{\text{f}}^{15 \text{Hz}}$), where \textit{T}$_{\text{f}}^{1 \text{KHz}}$ and \textit{T}$_{\text{f}}^{15 \text{Hz}}$ represent \textit{T}$_{\text{f}}$ at 1 KHz and 15 Hz, respectively. A quantitative evaluation of $\Delta$\textit{T}$_{\text{f}}$($\omega$) is given by $\Delta$\textit{T}$_{\text{f}}$/[\textit{T}$_{\text{f}}\,\Delta$(log$_{10}$($\omega$)], which could represent both SG and SPM, which would be of higher values in the case of SPM \cite{r23}. The values for ZF200 and ZF500 were found to be 0.02 and 0.04, respectively, being in agreement with SG and not SPM behaviour.

\vspace{-2.5mm}
%

%
\vspace{-1mm}
\begin{table}[h!]
\caption{Spin glass freezing temperature, spin flipping time, and critical exponent obtained from dynamical scaling analysis.}
\vspace{-2mm}
\begin{center}
\begin{tabular}{ c  c  c  c  c  c  c }
\hline
	 & & 	 & & 	 & & 	 \\[-1.4ex]
		& &\textit{T}$_{\text{SG}}$ & & $\tau_{0}$ & & z$\nu$ \\[0.3ex]
Sample & &(K) & & (s) & & 	 \\[0.3ex]
\hline
	 & & 	 & & 	 & & 	 \\[-1.4ex]
{ZF200} & & 48.6 & & 2.0 x 10$^{-8}$ & & 3.8\\[0.3ex]

{ZF500} & & 34.5 & & 5.2 x 10$^{-8}$ & & 5.5\\[0.3ex]

\hline
\vspace{-9mm}
\end{tabular}
\end{center}
\label{table:spin_glass}
\end{table}

\begin{figure*}[htb!]
\centering
\includegraphics[scale=0.583]{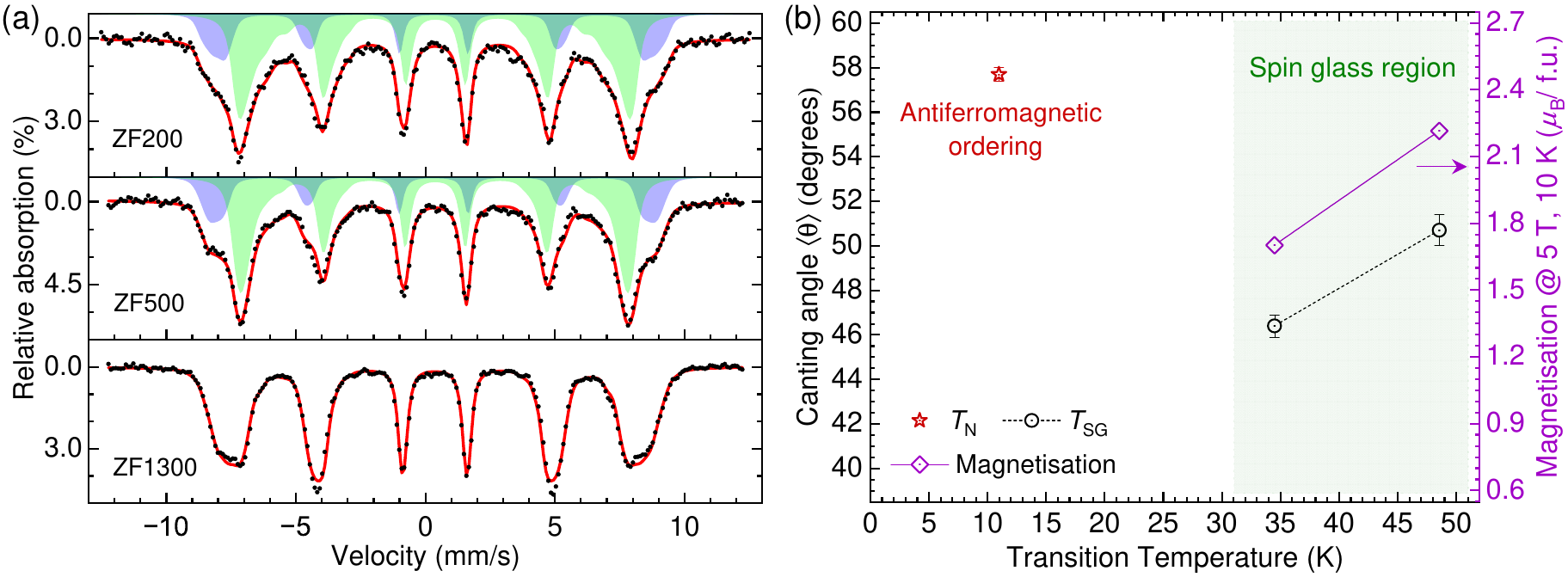}
\vspace{-7.0mm}
\caption{(a) M{\"o}ssbauer spectra of samples ZF200 to ZF1300 recorded at 4.3 K in an external magnetic field of 5 T along the $\gamma$-ray propagation direction. Subspectra of A- (blue) and B-site (green) Fe$^{3+}$ were reproduced via distributions of the effective magnetic field to take into account asymmetric line profiles in the experimental data. (b) Mean canting angle (derived from in-field M{\"o}ssbauer spectra) in the antiferromagnetic and spin glass state. \textit{T}$_{\text{SG}}$ dependence of $\langle \theta \rangle$ and magnetisation manifests their commensurate relationship in the spin glass state.}
\vspace{-5mm}
\label{fig:Mossbauer_NEW}
\end{figure*}

Dynamical scaling analysis was performed using the relation $\tau$/$\tau_{o}$ = [(\textit{T}$_{\text{f}}$\,\textbf{--}\,\textit{T}$_{\text{\text{SG}}}$)/\textit{T}$_{\text{SG}}$]$^{-z\nu}$, where $\tau_{o}$, z$\nu$ and \textit{T}$_{\text{SG}}$ are the spin-flipping time, critical exponent, and the spin glass freezing temperature (i.e. \textit{T}$_{\text{f}}$' at \textit{f} $\rightarrow$ 0). The obtained values are shown in Table I. In the case of the nanocrystalline ZnFe$_{2}$O$_{4}$ sample, $\tau_{o}$ is $\approx$ 10$^{-8}$ s. Figure~\ref{fig:AC_Susceptibility}(b) shows the dependence of $\tau$ with [(\textit{T}$_{\text{f}}$\,--\,\textit{T}$_{\text{SG}}$)/\textit{T}$_{\text{SG}}$]$^{-z\nu}$. Although in general $\tau_{o}$ $\approx$ 10$^{-13}$ s for SG systems, higher values indicating longer flipping time have been reported \cite{Hanasaki2007,Singh2008,r24}. However, for ZF1300, no frequency dependence was observed supporting AFM behaviour as indicated by dc susceptibility.

In certain cases of fine-particle ferrimagnetic (FiM) oxides, the net magnetic moment does not align even under high magnetic fields. This phenomenon occurs because surface spins exhibit greater canting compared to those in the interior core \cite{a_star}. In NiFe$_{2}$O$_{4}$, spin canting not only occurs at the surface but also within the core due to magnetic crystalline anisotropy (MCA) resulting from changes in the crystal field when Ni$^{2+}$ occupies the tetrahedral site \cite{c_star}. In contrast, for ZnFe$_{2}$O$_{4}$, the orbital moment corresponding to Fe$^{3+}$ is quenched (Fe$^{3+}$ has 3\textit{d}$^{5}$ electrons), similar to NiFe$_{2}$O$_{4}$, but Zn$^{2+}$ is diamagnetic, unlike Ni$^{2+}$, signifying that MCA has no role in the canting of the core spins canting in ZnFe$_{2}$O$_{4}$. Studies using nuclear magnetic resonance confirm the coexistence of FiM ordering and AFM interactions. They also indicate that spins at the B sites, taking part in both AFM and FiM ordering, are canted. This observation aligns with theoretical predictions, which suggest that spin canting occurs in the presence of competing interactions, such as FiM/AFM \cite{d_star}. Since it has been proposed that in FiM oxides, the frustrated spins get frozen and behave like a spin glass \cite{r11,r12}, we confirm that, in the case of ZnFe$_{2}$O$_{4}$, the AFM/FiM interactions are primarily responsible for spin canting to exist regardless of being core or surface spins.

To further understand the specific nature of the magnetic ground state reliant on the local spin characteristics of the investigated materials, we used $^{57}$Fe M{\"o}ssbauer spectroscopy, being sensitive to the local surroundings of the Fe nuclei. Therefore, it can provide valuable information, especially on surface spin canting on the atomic scale in materials dominated by finite-size effects \cite{moss1,moss2} or spin frustration effects in general.

Spectra recorded in an external magnetic field of 5 T, as shown in Figure~\ref{fig:Mossbauer_NEW}(a), display two partially overlapping subspectra representing Fe$^{3+}$ at octahedral (B site, green) and tetrahedral (A site, blue) lattice positions, respectively. The site occupation of Fe$^{3+}$ can be inferred from the relative areas of these subspectra. For ZF200 and ZF500, when applying a magnetic field of 5 T, we yield estimated inversion parameters of ca. 0.59 and 0.60, respectively, though these values are presumably less reliable due to the stronger overlap of A- and B-site contributions. However, this indicates that the sample material exhibits a rather random site occupation for lower annealing temperatures \textit{T}$_{\text{A}}$, while ending in a state much closer to the ideal spinel structure for \textit{T}$_{\text{A}}$ = 1300 $^{\text{o}}$C, as indicated by the antiferromagnetic behaviour of this sample, where individual contributions can no longer be resolved. 

The transition from FiM to AFM behaviour here is clearly visible also via the relative line intensities in the M{\"o}ssbauer spectra: As the spin canting angle, being the average angle between the spin and the $\gamma$-radiation direction, is directly correlated to the intensity ratio \textit{R}$_{23}$ = \textit{I}$_{2(5)}$/\textit{I}$_{3(4)}$ with \textit{I}$_{2}$ = \textit{I}$_{5}$ and \textit{I}$_{3}$ = \textit{I}$_{4}$ being the spectral area of line 2 (or 5) and line 3 (or 4) by $\langle \theta \rangle$ = arccos[(4 \textbf{--} \textit{R}$_{23}$)/4 + \textit{R}$_{23}$)]$^{1/2}$ \cite{moss3}, a distinct variation in magnetic alignment behaviour is evident in the spectra and with the spin canting angles as shown in Figure~\ref{fig:Mossbauer_NEW}(b). It displays the variation of the mean canting angle for ZF1300 with antiferromagnetic ordering, and other samples with spin glass nature, with respect to the corresponding magnetic transition temperature, revealing a peculiar behaviour.

Samples in the spin-glass region display a similar trend in canting angle and 5 T magnetisation. As spin frustration increases, the inability to follow the external field results in a decreasing net magnetisation in the field direction. This effect can be explained only by considering the effect of varying inversion parameters in the samples on the saturation magnetisation. In-field spectra pointed towards a rather random ion occupation of the spinel lattice positions for sample ZF200 and an increasing Fe$^{3+}$ B-site preference upon rising annealing temperature, resulting in a moderate A-site sublattice magnetisation and strongly increased B-site magnetisation, for samples prepared at low \textit{T}$_{\text{A}}$, and thereby in a distinct rise in \textit{M}$_{\text{S}}$, yielding higher 5 T magnetisation values even for more frustrated spin arrangements. For ZF1300, however, when approaching complete Zn$^{2+}$ A-site placement, a far higher spin canting angle is observed due to the transition from FiM to AFM behaviour, making the spin orientation mainly unaffected by external magnetic fields. We show the distribution of effective magnetic fields for the investigated samples at 4.3 K at 5 T, and the zero-field M{\"o}ssbauer spectra of ZF200 at 4.3 and 80 K, in the Supplemental Material~\cite{SM}.

\vspace{-5.5mm}
\section{CONCLUSION}
\vspace{-3.5mm}
To further clarify the effects of particle size and cation occupation in ZnFe$_{2}$O$_{4}$, particles were treated at temperatures between 200 and 1300 $^{\text{o}}$C, presenting a transition from bulk-like antiferromagnetic ordering for the highest calcination temperatures towards a behaviour dominated by spin–glass like effects for samples treated at lower temperatures. While magnetometry experiments could verify that the particles do not follow standard superparamagnetic behaviour, previously often connected to ZnFe$_{2}$O$_{4}$ particle magnetism in the literature, ac-susceptometry and in-field M{\"o}ssbauer spectroscopy were applied to study correlations of transition temperatures, spin frustration, and high-field magnetisation. This approach indicated the particles' magnetic behaviour to be determined by different degrees of disorder in cation placement rather than by particle size, establishing magnetic disorder as the governing parameter of the ground state, emphasising the importance of clarifying the correlation of interdependent particle parameters when interpreting this complex system.\\[-1.0ex]

\small
\hspace{-3.5mm}\textbf{ACKNOWLEDGEMENT}
\vspace{2mm}

The authors are thankful to Mr Ulrich von H\"{o}rsten for the M{\"o}ssbauer spectroscopy data collection. The authors extend their heartfelt condolences to the family of Professor Werner Keune, whose passing is deeply mourned. His insight and contributions to this work were invaluable, and his absence has been profoundly felt by the team. Partially funded by the Deutsche Forschungsgemeinschaft (DFG, German Research Foundation) -- Project-ID 405553726 -- TRR 270, project B05. \\[-0.5ex]

\vspace{-1.5mm}
\hspace{-3.7mm}*\,Corresponding authors:\\[0.9ex]
\hspace{-3.7mm} M.\,Viswanathan: {\hypersetup{urlcolor=blue!85!black}\href{mailto:viswanathan.mohandoss@outlook.com}{viswanathan.mohandoss@outlook.com}};\\[0.3ex]
\hspace{-3.7mm} P.\,S.\,Anil\,Kumar: {\hypersetup{urlcolor=blue!85!black}\href{mailto:anil@iisc.ac.in}{anil@iisc.ac.in}}\\[-4.5ex]


\nocite{apsrev42Control}
\bibliographystyle{apsrev4-2}
\bibliography{ZF_refs}

\clearpage

\maketitle
\onecolumngrid

\begin{center}
\large{\textbf{Supplemental Material for}} \\[0.2ex]

\textbf{Disorder-driven emergence of spin glass states in ZnFe$_{2}$O$_{4}$ particles} \\[4.0ex]

\normalsize

M. Viswanathan,$^{1}$* D. Venkateswarlu,$^{1}$ F. Stromberg,$^{2}$ J. Landers,$^{2}$ W. Keune,$^{2}$ H. Wende,$^{2}$ and P. S. Anil Kumar$^{1}$*\\[1.5ex]

$^{1}$\textit{Department of Physics, Indian Institute of Science, Bangalore-560012, India}.\\[0.7ex]

$^{2}$\textit{Faculty of Physics and Center for Nanointegration Duisburg-Essen (CENIDE)}.\\[0.2ex]

\textit{University of Duisburg-Essen, D-47057 Duisburg, Germany}.\\[0.5ex]

\end{center}




\hspace{4mm}*\,Corresponding authors: M.\,Viswanathan: {\hypersetup{urlcolor=blue!85!black}\href{mailto:viswanathan.mohandoss@outlook.com}{viswanathan.mohandoss@outlook.com}};\\[-2.5ex]

\hspace{41mm}P.\,S.\,Anil\,Kumar: {\hypersetup{urlcolor=blue!85!black}\href{mailto:anil@iisc.ac.in}{anil@iisc.ac.in}}\\[7.0ex]

\renewcommand{\thefigure}{S\arabic{figure}}
\setcounter{figure}{0}

\renewcommand{\thetable}{S\arabic{table}}
\setcounter{table}{0}

\vspace{-5mm}
\begin{figure}[h]
\centering
\includegraphics[scale=0.45]{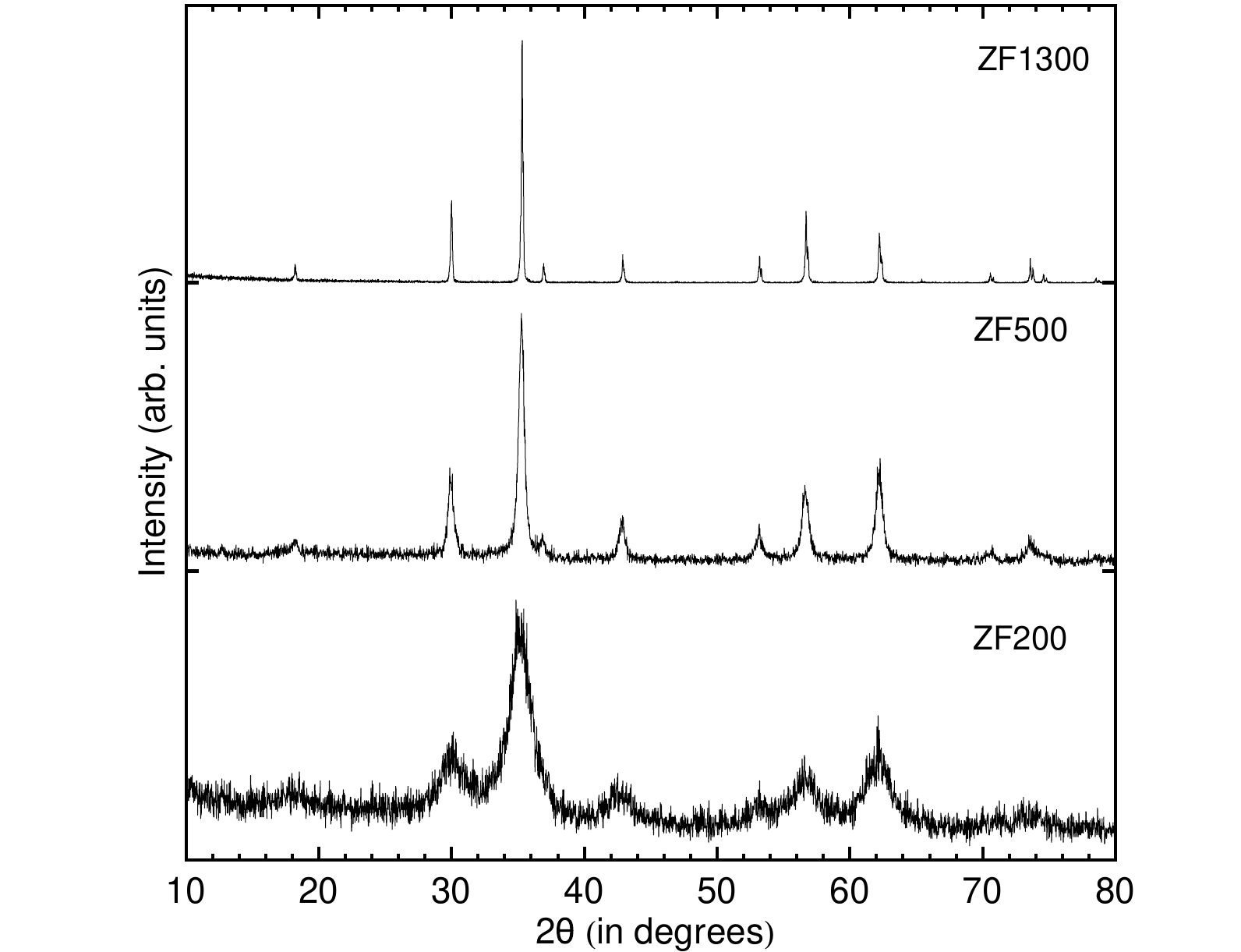}
\vspace{-2.5mm}
\caption{X-ray diffraction pattern of ZnFe$_{2}$O$_{4}$ samples calcined at various temperatures.}
\label{fig:XRD}
\end{figure}

\vspace{-7mm}

\begin{table}[h]
\caption{Crystallite size of ZnFe$_{2}$O$_{4}$ samples calculated using Scherrer’s formula derived from the high-intensity (311) peak.}
\vspace{-2mm}
\begin{center}
\begin{tabular}{ c  c  c  c  c  c  c }
\hline
	 &  	 &  	 &  	 \\[-1.4ex]
Sample & &Calcination &  Crystallite \\[0.3ex]
       & &temperature ($^{\text{o}}$C) & size (nm)	 \\[0.3ex]
\hline
	 &  	 &  	 &  	 \\[-1.4ex]
{ZF200} & & 200 &  4.2\\[0.3ex]
{ZF500} & & 500 &  17.1\\[0.3ex]
\hline

\end{tabular}
\end{center}
\label{table:spin_glass}
\end{table}

\newpage
\vspace{-5mm}
\begin{figure}[h]
\centering
\includegraphics[scale=0.66]{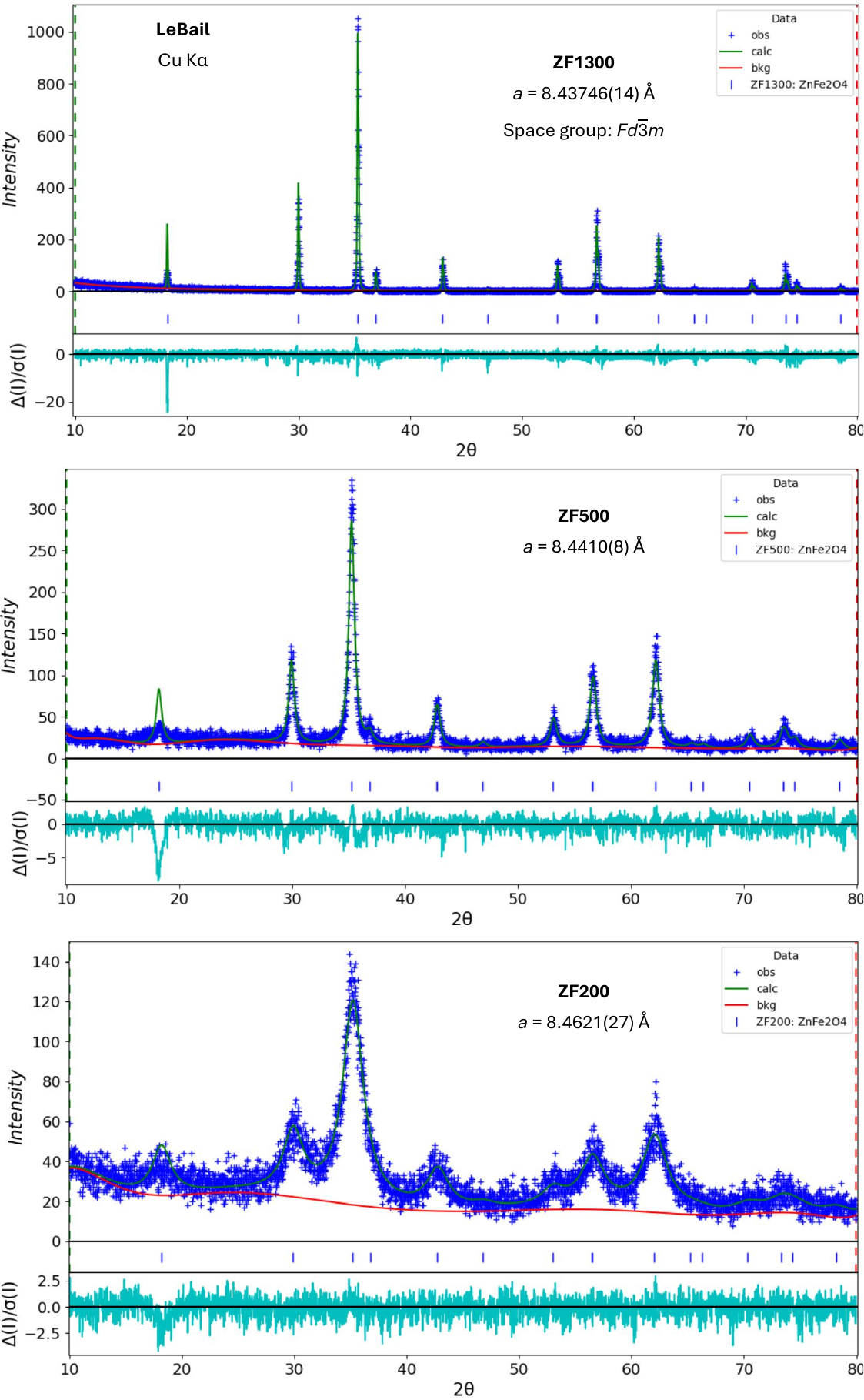}
\vspace{-3.5mm}
\caption{Le Bail fits of XRD pattern of the zinc ferrite samples.}
\label{fig:XRD_LeBail}
\end{figure}

\vspace{-3mm}
\begin{singlespace}
Le Bail refinements confirm the phase purity of the samples. Since Fe and Zn have similar X-ray scattering factors, Rietveld refinement of the cation distribution was not performed. Furthermore, Cu K$\alpha$ radiation can lead to Fe fluorescence, and peak broadening in nanocrystalline samples limits conventional diffraction analysis of the average long-range structure.
\end{singlespace}

\newpage

\begin{figure}[h]
\centering
\includegraphics[scale=0.409]{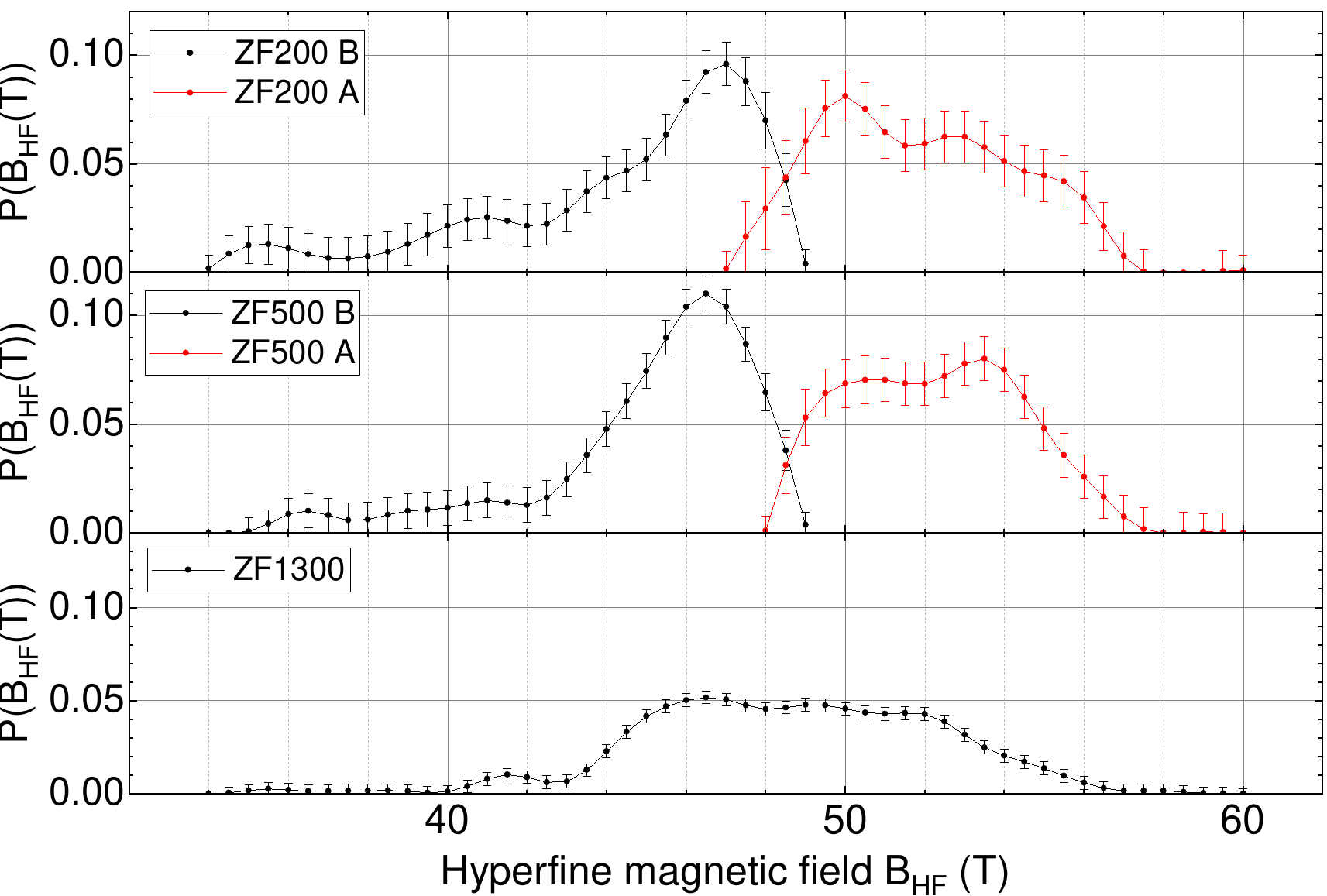}
\vspace{-2mm}
\caption{Distribution of effective magnetic fields, P(B$_{\text{HF}}$) for the investigated samples at 4.3 K at 5 T.}

\label{fig:Mossbauer_Supp}
\end{figure}

\vspace{-2mm}
\begin{figure}[h]
\centering
\includegraphics[scale=0.54]{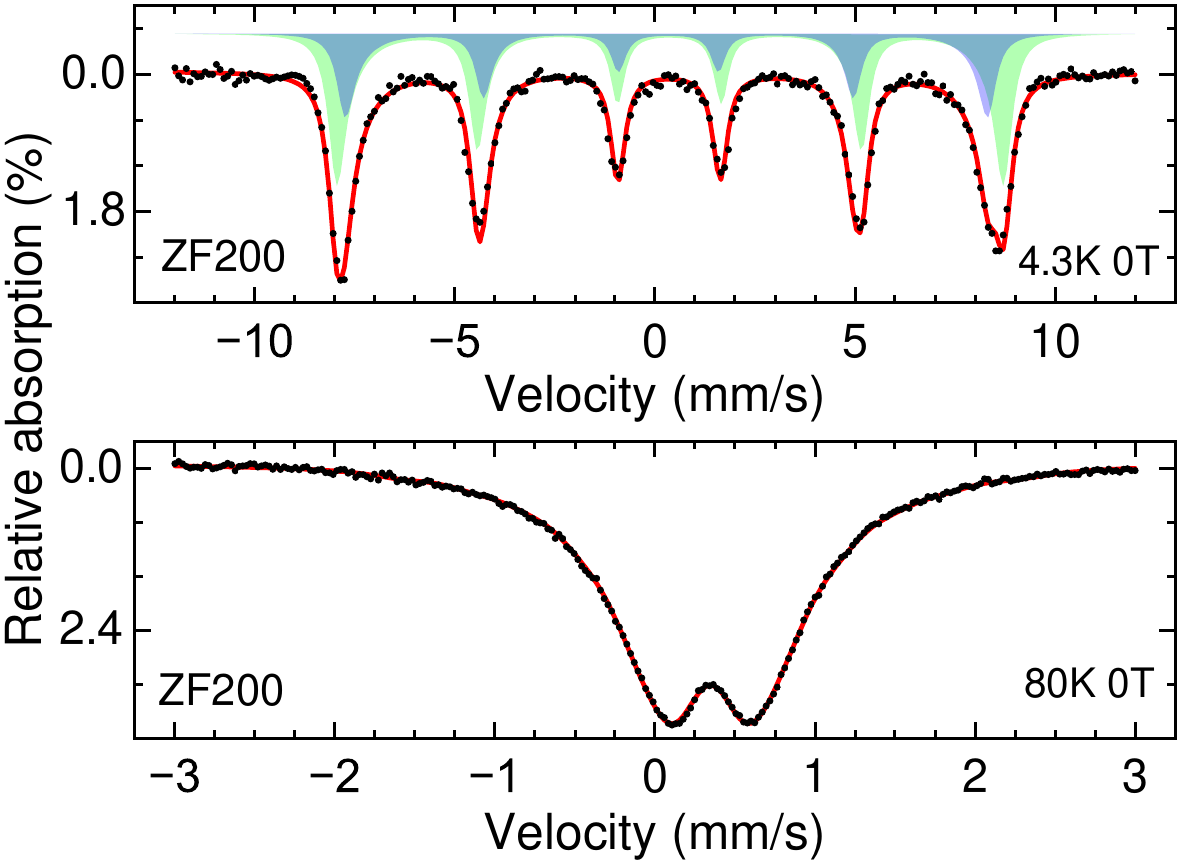}
\vspace{-2mm}
\caption{Mössbauer spectra of ZF200 sample recorded in the absence of magnetic fields at 4.3 K and 80 K, respectively. A distribution in quadrupole splitting was used to reproduce the broadened doublet similar to a superparamagnetic state; the beginning relaxation dynamics at 4.3 K for the A- (blue) and B-site (green) subspectra have been modelled using a multispin relaxation model [1].}

\label{fig:Mossbauer_Supp}
\end{figure}

\vspace{-2mm}

At 80 K, sample ZF200 displays a broadened doublet spectrum assigned to a state of fast relaxation close to the Mössbauer spectroscopy time window of ca. 5 ns. While ZFC-FC data in Fig. 1 imply a completely para- or superparamagnetic state at temperatures above ca. 50 K, using the ``faster'' Mössbauer spectroscopy, particles likely still exhibit partially magnetically blocked behaviour even at 80 K.

At 4.3 K, on the other hand, ZF200 experiences only the beginning of superspin dynamics, leading to a slight asymmetric broadening of the absorption lines.

\vspace{4mm}

\hspace{-5.5mm}\textbf{References}

\hspace{-5.5mm}[1] D. H. Jones and K. K. P. Srivastava, Phys. Rev. B \textbf{34}, 7542 (1986).

\end{document}